\documentclass[11pt,a4paper]{article}
\usepackage[T1]{fontenc}
\usepackage[utf8]{inputenc}
\usepackage{lmodern,microtype}
\usepackage[margin=24mm]{geometry}
\usepackage{amsmath,graphicx,booktabs,tabularx}
\usepackage[round,authoryear]{natbib}
\usepackage[font=small,labelfont=bf]{caption}
\usepackage{placeins,xcolor,fancyhdr,tikz}
\usetikzlibrary{arrows.meta}
\usepackage[colorlinks=true,linkcolor=black,citecolor=black,urlcolor=blue!45!black]{hyperref}
\newcommand{\COtwo}{CO\textsubscript{2}}
\newcommand{\sg}{S_{\mathrm g}}
\newcommand{\ratio}{K_z/K_h}
\newcommand{\na}{\textemdash}
\usepackage{authblk}

\title{Developing a CO\textsubscript{2} Storage Study with a Simulation Agent\\[4pt]\large A Worked Investigation Based on SPE11}
\author{Jakob Torben}
\author{Olav M{\o}yner}
\author{Knut-Andreas Lie}
\affil{Department of Mathematics and Cybernetics\\
       SINTEF Digital, Oslo, Norway}
\date{\today}
\begin{document}
\maketitle
\vspace{-12pt}

\begin{abstract}
    A computational storage study requires more than an executable flow model. Researchers must decide which assumptions to investigate, organize comparisons, check numerical effects, and revise the questions as results emerge. We demonstrate how substantial parts of this work can be delegated to a simulator-connected language-model agent under expert supervision. Using Makker with JutulDarcy, we developed a synthetic \COtwo{} storage study based on the SPE11B geometry, starting from a stratigraphic sketch, approximate properties, and fifteen years of synthetic monitoring data. The user introduced the main study questions and provided methodological guidance; the agent constructed models, ran simulations, and developed follow-up investigations within those questions. A user-specified parameter scan retained eleven models with four distinct migration forecasts. The agent used those differences to compare additional measurements, tested the numerical robustness of their predicted responses, and recommended a spatial plume observation. When the new data favoured models that failed the pressure screen on the finer grid, it initiated a local parameter refinement without relaxing the screen. It also retained an alternative predicting early seal entry and showed that neither of the existing monitoring points would provide advance warning of that event. Comparison with a hidden synthetic reference reveals remaining forecast errors and limits the interpretation of the fitted models. Together, these examples document delegation of both computational execution and result-dependent development of a study. Expert guidance can operate at the level of questions and methodological decisions while the agent develops and executes substantial parts of the analysis.\looseness=-1
\end{abstract}

\section{Introduction}
Setting up a simulation is only the beginning of a computational study. Once a first result is available, the researcher must decide whether it answers the intended question, whether an apparent physical effect could be numerical, and which additional calculation would be informative. In subsurface modelling, this work may involve changing geological assumptions, comparing injection scenarios, fitting monitoring data, and examining several models that explain the observations but predict different outcomes. The study develops through these decisions. Its implementation requires repeated movement between scientific questions, simulator configuration, scripts, numerical diagnostics, and interpretation.

The eleventh SPE Comparative Solution Project (SPE11) provides a useful setting in which to examine this work. Its three variants define increasingly demanding \COtwo{} storage problems, from a laboratory-scale two-dimensional geometry to field-scale two- and three-dimensional models~\citep{Nordbotten2024}. Eighteen research and industrial groups contributed valid results to the comparative study. Although broad qualitative agreement was obtained, several storage quantities showed substantial variation. The comparative analysis identified effects associated with thermal processes, dissolution-driven mixing, and grid resolution, and also emphasized the importance of choices made while setting up, conducting, and reporting the simulations~\citep{Nordbotten2025}. This experience makes the work surrounding the simulator a relevant object of investigation in its own right.

Language-model agents can undertake parts of this work by using scientific software through executable tools. They can retrieve documentation, write and modify code, run simulations, and use the outputs to decide what to do next. Demonstrations extend from laboratory experimentation, as in Coscientist~\citep{Boiko2023}, to computational research and manuscript generation, as in the AI Scientist~\citep{Lu2024}. These developments motivate a concrete question for simulation practice: what can a user delegate when the assignment specifies a scientific objective but leaves many of the intermediate choices open?

In reservoir simulation, JutulGPT demonstrated model construction and reconstruction through iterative interaction with the JutulDarcy simulator~\citep{Lie2026}. Our subsequent ECMOR contribution developed this approach for constructing and revising differentiable reservoir models through dialogue~\citep{Lie2026ECMOR}. A companion study examines how this collaboration extends to numerical investigations, using examples of \COtwo{} injection ensembles, geothermal development, and reservoir modelling from interpreted geological surfaces~\citep{Lie2026COMG}. Across these examples, the user and agent use simulation results to revise modelling assumptions and decide which analyses to pursue next.

Other approaches include Open-DARTS-MCP, which exposes simulator functionality through documentation retrieval, constrained input schemas, and typed tool interfaces~\citep{Novikov2026}, and PetroGraph, which combines agents for model review, parameterization, optimization, execution, and reporting in reservoir history matching~\citep{Samigullin2026}. \citet{Taverniers2026Reliability} combine language-model interpretation
and proposed local repairs with deterministic routines for input construction and validation in \COtwo{} storage simulations using GEOS. Their tests distinguish successful execution and physical consistency from agreement with the requested problem, showing that these require complementary checks. \citet{Song2026Subsurface} investigate language models that interpret and modify reservoir simulation decks, with applications to connectivity analysis, history matching, and optimization of well locations and controls. Their multi-round examples use simulation feedback to guide subsequent model changes.

Here, we follow a single storage study through history matching, selection of additional monitoring data, and revision of migration forecasts. These stages allow us to examine how the results of one analysis inform the next: a history match raises an identifiability issue, a measurement prediction proves sensitive to resolution, or a new observation reveals that the current parameter sampling is inadequate.

Makker (Norwegian for ``teammate'') is an AI agent that works alongside users to set up simulations, examine the results, and decide what to do next~\citep{Torben2026Makker}. We use it to investigate this capability in a synthetic storage scenario derived from SPE11B. The user guided the study through model construction, alternative assumptions, history matching, monitoring design, and forecast revision. Within these assignments, the agent chose and implemented follow-up calculations in response to its findings. We use \emph{scientific initiative} in this specific, observable sense: identifying a relevant subproblem within the assignment, giving a reason to investigate it, and carrying out an analysis that informs the next conclusion. This does not require that the agent originate the overall research question or work without supervision.

The scenario concerns a planned second injector and the information available before it is confirmed. Sparse monitoring data initially admit several migration forecasts. This creates a reason to investigate additional measurements and then reconsider the models when new data arrive. History matching and monitoring design are established subjects: for example, \citet{Crain2024} integrate monitoring-well optimization with subsequent data assimilation, while \citet{Wang2025} combine monitoring-well and interpreted seismic information in a history-matching framework. Our contribution concerns how an agent develops and connects such tasks under guidance. We do not propose a new inverse method or a formal optimal-design criterion.\looseness=-1

The article presents a worked demonstration, supported by the full interaction record, generated scripts, numerical exports, and comparison with a hidden reference model. We examine both the computational work delegated to the agent and specific choices it makes within that work. The SPE11 setting provides geological complexity and a familiar scientific context; the experiment does not reproduce the official benchmark protocol. Nor do we compare its duration with historical SPE11 participation or estimate a manual time saving. The directly observable result is the extent and quality of the work performed from the supplied instructions, together with the guidance and corrections that were needed.

\section{Agent and study design}
\label{sec:design}

The experiment combines an open modelling task with a synthetic reference that is withheld from the agent. The user supplied incomplete site information and successive study objectives; the interaction record and numerical exports provide the evidence for assessing how the agent developed the investigation.

\subsection{A simulation environment for an evolving study}
In the configuration used for this study, Makker connected a language model to a persistent Julia environment and to tools for reading simulator documentation and source code, editing files, running simulations and numerical analyses, plotting results, and producing reports. The simulation backend was JutulDarcy, an open-source reservoir simulator supporting automatic differentiation and adjoint calculations~\citep{Moyner2025}. Throughout the investigation, a researcher with experience in reservoir simulation interacted with a single conversational agent through natural-language instructions. In the following, we refer to the two participants as the user and the agent.

The persistent environment allowed successive requests to build directly on earlier work. Models, simulation results, and analysis functions remained available throughout the investigation. The agent could inspect these objects, modify the model, and implement additional analyses as new questions arose. For example, when the user introduced additional monitoring options, the agent could use the previously calibrated models to predict and compare the corresponding measurements. Such operations could be implemented during the investigation without extending the simulator interface or anticipating the questions in advance. The user could inspect the resulting model choices, plots, and explanations and redirect the investigation as needed.

At the time of the study, Makker was named JutulAgent. The session used version 0.2.2.dev1, development checkout \texttt{cd18de0}, and the recorded language-model identifier \texttt{openai:gpt-6.1-sol}. Tool execution used automatic approval. The archived environment records Julia 1.12.6, Jutul 0.5.5, and JutulDarcy 0.4.0. These identifiers describe the demonstrated configuration. The record does not establish a fixed inference configuration or reproducibility of every language-model response.\looseness=-1

Makker has since developed into a general environment for computational science~\citep{Torben2026Makker,Makker2026}. It provides persistent Python and Julia sessions, supports external programs and long-running computations, and records the interaction and computational results for subsequent inspection. Plugins provide access to specialist software and guidance on its use. For example, the reservoir simulation plugin combines JutulDarcy~\citep{Moyner2025} and OPM Flow~\citep{Rasmussen2021} and includes guidance on comparing results from the two simulators. Makker can also use external visualization and post-processing tools such as ResInsight~\citep{ResInsight2026} to examine simulation results. Makker can operate as a standalone agent or provide a computational environment for other agents through the Model Context Protocol.

\subsection{A storage scenario derived from SPE11B}
\label{sec:scenario}
\begin{figure}[tb]
\centering
\includegraphics[width=\linewidth]{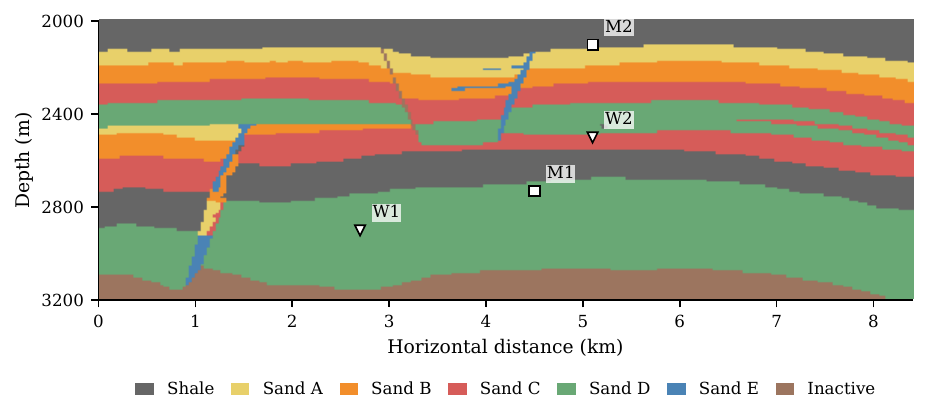}
\caption{Digitized stratigraphic sketch and supplied injector and monitoring locations. The agent assigned facies to a $30\,\mathrm{m}\times10\,\mathrm{m}$ grid from the sketch. Well W1 operates from year 0; well W2 is planned to start in year 25, subject to confirmation in year 20. Monitoring point M1 lies in Sand D below the lower shale, and monitoring point M2 lies in the upper seal. The display exaggerates the vertical scale.}
\label{fig:geometry}
\end{figure}

The site is an $8400\,\mathrm{m}\times1200\,\mathrm{m}$ vertical section of thickness $1\,\mathrm{m}$, approximately 2000--3200\,m below sea level. Its geometry is derived from SPE11B and supplied as a facies-coloured stratigraphic sketch. The supplied site description assigns permeability and porosity to shale, five sand facies, and an impermeable region. Permeabilities range from 0.1\,mD in shale to 2000\,mD in the coarsest sand; the initial anisotropy ratio is approximately $\ratio=0.1$. The values are described as rough analogues. Figure~\ref{fig:geometry} shows the agent's digitized model.

Well W1 is located at horizontal position and depth $(2700,2900)$\,m and injects from year 0 to year 50. Well W2, at $(5100,2500)$\,m, is planned to inject from year 25 to year 50. Both inject pure \COtwo{} at $0.035\,\mathrm{kg\,s^{-1}}$ for the one-metre section. The aquifer initially contains brine, represented as fresh water in the simulations, and is approximately hydrostatic, with a pressure of about 300\,bar at W1. Temperature is prescribed to increase from $40\,^{\circ}\mathrm{C}$ at the top to $70\,^{\circ}\mathrm{C}$ at the base. Lateral boundaries connect to pressure-supported aquifers; the top and bottom are closed. These specifications define a simplified storage study, with different physics, boundary treatment, and reporting objectives from the official SPE11B problem.

The initial information includes synthetic annual monitoring data for years 0--15: W1 bottom-hole pressure and pressure and free-phase \COtwo{} saturation at monitoring point M1, $(4500,2730)$\,m, and monitoring point M2, $(5100,2100)$\,m. The stated pressure-noise level is 0.2\,bar and the saturation detection limit is 0.02. Neither monitor detects \COtwo{} during this history. The operator must confirm W2 at year 20, and one additional measurement option can be funded before then. The user subsequently offered three alternatives: six annual pressure readings at a new location, a vertical saturation log at a selected horizontal position, or a spatial plume outline at year 20. The options are assumed to fit the same notional budget. The agent was to recommend one option and, after receiving its data, advise whether the available evidence supported proceeding with the supplied W2 plan. W2's location, rate, and start time were already specified; choosing a new well location or optimizing its controls was not part of this assignment.

The plume outline was described to the agent as a repeat seismic survey, but it is an idealized observation of pixel-averaged saturation. It has $100\,\mathrm{m}\times25\,\mathrm{m}$ pixels and a nominal saturation threshold of 0.1, with near-threshold misclassification. No wave propagation or rock-physics inversion is performed. We therefore refer to it as a \emph{spatial plume observation}. The precise synthetic detection rule is given in Appendix~\ref{app:operators}; the agent was given the resolution and approximate threshold. The description accompanying the later observation also mentioned possible near-threshold misclassification, but did not specify the stochastic rule.

All observations were generated with a separate reference model in JutulDarcy, using immiscible flow on a $168\times48$ grid with 7448 active cells. Its Sand C, D, and E permeabilities were 750, 400, and 5000\,mD, compared with the supplied approximate values of 500, 1000, and 2000\,mD; its anisotropy ratio was 0.1. Relative permeability, well orientation, initialization, and lateral boundary selection also differed from the model subsequently built by the agent. The reference therefore lay outside the family used for history matching. Its parameters, saved states, and data-generation scripts were kept outside the agent's workspace. The user released the input sketch, site description, and monitoring history initially, followed by the measurement options and the selected observation at the relevant stages. After the investigation, we used the reference to assess the agent's forecasts. Section~\ref{sec:evidence} describes the supporting record.

\subsection{Study objectives and sequence of tasks}
The study was set at year 15, with a stratigraphic sketch, approximate rock properties, an injection plan, and fifteen years of monitoring data available to the agent. The operator would have to confirm the second injector, W2, at year 20. The investigation therefore addressed two questions: which future migration paths were consistent with the available information, including whether \COtwo{} would remain below the upper seal, and which additional measurement option would help distinguish those paths before the W2 decision?

\begin{figure}[tbp]
\centering
\begin{tikzpicture}[
  x=1cm,y=1cm,
  request/.style={draw=black!30,fill=black!3,line width=.45pt,
    text width=6.0cm,inner xsep=3mm,inner ysep=2.8mm,
    align=left,font=\footnotesize},
  response/.style={draw=blue!35!black,fill=blue!3,line width=.45pt,
    text width=7.2cm,inner xsep=3mm,inner ysep=2.8mm,
    align=left,font=\footnotesize},
  flow/.style={-{Stealth[length=1.7mm]},draw=black!45,line width=.6pt},
  exchange/.style={-{Stealth[length=1.9mm]},draw=blue!40!black,line width=.7pt}
]
\node[font=\small\bfseries,anchor=south] at (3.3,0.4) {User};
\node[font=\small\bfseries,anchor=south] at (11.3,0.4) {Agent};

\node[request,minimum height=2.20cm] (u1) at (3.3,-0.90)
  {\textbf{1. Construct the model}\\
   Use the sketch, properties, and supplied W1/W2 plan. Simulate to year 50 and list assumptions.};
\node[response,minimum height=2.20cm] (a1) at (11.3,-0.90)
  {Built and ran the model. Compared with years 0--15 of monitoring data and found a pressure mismatch.\\
   \textit{Initial model: Section~\ref{sec:initial}.}};

\node[request,minimum height=2.25cm] (u2) at (3.3,-3.50)
  {\textbf{2. Explore uncertain assumptions}\\
   Test alternatives. Does CO$_2$ stay below the upper seal in all cases?\\
   \textit{Intervention: stop one slow run.}};
\node[response,minimum height=2.25cm] (a2) at (11.3,-3.50)
  {Completed nine cases, including the initial model. Added diagnostics to distinguish seal contact from entry missed by monitor M2.\\
   \textit{Sensitivity study: Section~\ref{sec:initial}.}};

\node[request,minimum height=2.65cm] (u3) at (3.3,-6.35)
  {\textbf{3. Match the monitoring history}\\
   Request adjoint-based calibration.\\
   \textit{Interventions: extend the time limit; then specify a scan of Sand C/D permeability and anisotropy.}};
\node[response,minimum height=2.65cm] (a3) at (11.3,-6.35)
  {Found inconsistent gradients in its setup. Ran the scan with five levels per multiplier and three anisotropy ratios; chose pressure weighting and cutoff.\\
   \textbf{75 tested $\rightarrow$ 11 retained $\rightarrow$ 4 forecast groups.} \textit{Section~\ref{sec:history}.}};

\node[request,minimum height=2.20cm] (u4) at (3.3,-9.18)
  {\textbf{4. Select a measurement}\\
   Choose one option: pressure readings, a saturation log, or a spatial plume observation. Select locations as needed.};
\node[response,minimum height=2.20cm] (a4) at (11.3,-9.18)
  {Predicted all three options for the 11 retained models. Checked resolution and threshold effects; recommended the spatial observation.\\
   \textit{Measurement comparison: Section~\ref{sec:measurement}.}};

\node[request,minimum height=2.65cm] (u5) at (3.3,-12.00)
  {\textbf{5. Update models and advice}\\
   Supply the recommended observation. Request updated forecasts and advice before confirming the existing W2 plan.};
\node[response,minimum height=2.65cm] (a5) at (11.3,-12.00)
  {Found that leading plume matches failed the original-grid pressure screen. Tested six nearby combinations: two passed both criteria. Kept two nearby cases and the connected case as alternatives.\\
   \textit{Updated models and advice: Sections~\ref{sec:refinement}--\ref{sec:forecasts}.}};

\node[request,minimum height=1.65cm] (u6) at (3.3,-14.55)
  {\textbf{6. Report the study}\\
   Request a standalone report, including remaining uncertainty.};
\node[response,minimum height=1.65cm] (a6) at (11.3,-14.55)
  {Produced an HTML report with results, assumptions, and limitations.};

\foreach \k in {1,2,3,4,5,6}
  \draw[exchange] (u\k.east) -- (a\k.west);
\foreach \k/\j in {1/2,2/3,3/4,4/5,5/6} {
  \draw[flow] (u\k.south) -- (u\j.north);
  \draw[flow] (a\k.south) -- (a\j.north);
}
\end{tikzpicture}
\caption{Sequence of user requests and agent work, with references to the corresponding results sections. The six rows follow the interaction, not simulated reservoir time; wording is condensed from the record. The user also stopped one slow sensitivity run and twice redirected calibration, as shown in rows 2 and 3. W2's location and operating schedule were supplied at the start; the later advice concerns confirmation of that plan. All stages used the same conversational agent. This diagram was prepared for the article from the session record.}
\label{fig:sequence}
\end{figure}
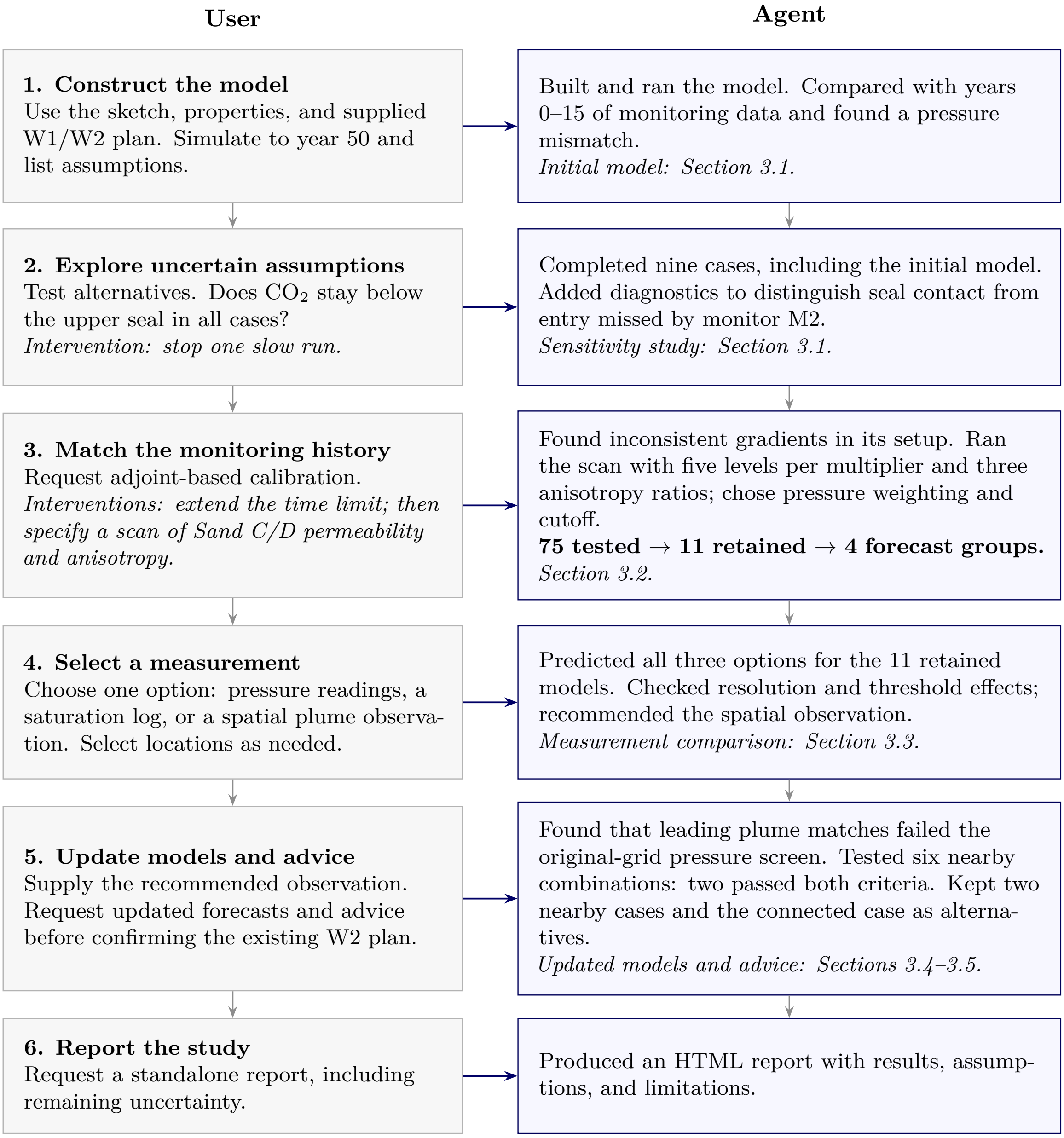

Figure~\ref{fig:sequence} summarizes the interaction. The user first asked the agent to build a reservoir model and simulate the planned fifty-year injection period, then to propose and test alternatives to the uncertain assumptions. The second request explicitly asked whether \COtwo{} stayed below the upper seal in all these cases. The user next requested history matching: adjusting selected rock properties to reproduce the synthetic monitoring data from years 0--15. A \emph{candidate model} denotes one choice of properties within the same geological geometry. After an unsuccessful gradient-based attempt, the user requested a parameter scan. The agent tested 75 combinations of two permeability multipliers and three anisotropy ratios. Eleven satisfied both the pressure-change criterion and the absence of detected \COtwo{} at the monitors. The agent forecast all eleven to year 50 and grouped their migration behaviour into four distinct outcomes. Thus, the scan itself provided the history match; the eleven retained models were not each subjected to a further optimization at this stage.

The user subsequently asked the agent to compare the three alternative measurement options described in Section~\ref{sec:scenario} and recommend one within the available budget. For all eleven retained models, the agent predicted what each option would measure, seeking to distinguish the four forecast groups. The user then supplied the synthetic spatial plume observation recommended by the agent and requested revised forecasts and advice on confirming the existing W2 plan. The update led the agent to test six nearby parameter combinations on the original grid, yielding two models that satisfied both the historical and new spatial criteria. These two working fits, two nearby alternatives, and the connected alternative informed its final advice. Sections~\ref{sec:refinement}--\ref{sec:forecasts} explain their different status. A final request asked for a standalone report.

The user intervened three times during these six assignments: to stop a slow sensitivity run, to allow more time for calibration, and to replace an unsuccessful adjoint-based calibration with a prescribed parameter scan. The last intervention specified the variables, ranges, anisotropy families, use of pressure changes, and a check on the original grid. The agent chose the number of scan levels, the noise weighting, and the pressure acceptance threshold, and developed further checks within the assignments.

\subsection{Model comparison and forecast quantities}
\label{sec:comparison}
The agent constructed the initial model on a $280\times120$ Cartesian grid with 31\,074 active cells. It used two-component \COtwo{}--water flow with local phase equilibrium, dissolution and water vaporization, and prescribed temperature. For history matching, the agent coarsened the grid to $70\times40$ cells. It subsequently checked selected permeability multipliers and anisotropy ratios by applying them to the corresponding facies on the initial $280\times120$ grid and rerunning the simulations from the initial state. The transferred quantities were model parameters, not coarse-grid pressure or saturation fields. We refer to the finer grid as the \emph{original grid}; these checks did not establish grid convergence.

The successful history-matching step used a \emph{parameter scan}: the agent ran the simulator for every combination in a prescribed set of parameter values. This is a simple form of history matching suitable for a small number of parameters; ensemble and gradient-based methods offer more advanced ways to explore or update larger parameter sets. The user specified Sand C and Sand D permeability multipliers between 0.25 and 2, applied to the supplied values of 500 and 1000\,mD. Sand D contains W1 and M1, while Sand C contains the planned W2 completion. These sands therefore form expected migration pathways from the injectors, although the plume can also move through other facies. The agent chose five logarithmically spaced values for each multiplier. Combining each pair with the three requested vertical-to-horizontal permeability ratios, $\ratio\in\{0.01,0.1,1\}$, gave $5\times5\times3=75$ candidate models. We call these anisotropy families \emph{stratified}, \emph{baseline}, and \emph{connected}, respectively. They share the same facies geometry but represent strongly reduced vertical permeability, the supplied anisotropy, and equal vertical and horizontal permeabilities.\looseness=-1

At the user's request, the agent compared pressure changes from the first reading in each series at W1, M1, and M2, using the procedure detailed in Appendix~\ref{app:pressure}. It subtracted the first simulated pressure from the simulated series and the first observed pressure from the observed series. This removes a constant pressure offset between the two. The agent chose a \emph{pressure score}, $Q$, that sums squared discrepancies in these changes, weighted by the stated measurement noise. Because every observed change in a series contains the error in its first reading, the errors in the changes are correlated; the weighting accounts for this shared contribution. Lower scores indicate closer agreement. A candidate passed if its score did not exceed a nominal 95th-percentile chi-square cutoff and its predicted saturation stayed below 0.02 at both monitors through year 15. Appendix~\ref{app:pressure} gives the covariance, degrees of freedom, and resulting cutoff. This screening rule selected models for further investigation without assigning probabilities to them.

For each retained model, the forecast covers the period beyond the monitoring history through year 50, with W2 starting in year 25. We summarize plume migration by three event times:
\begin{enumerate}
\item \emph{M1 detection}: when free-phase \COtwo{} first becomes detectable at the lower monitoring point.
\item \emph{Seal contact}: when the plume first reaches the rock immediately adjacent to the underside of the upper shale seal.
\item \emph{Seal entry}: when free-phase \COtwo{} first appears within that seal.
\end{enumerate}
A saturation threshold of 0.02 defines each event. If it is not reached by year 50, no event time is reported within the forecast horizon. Arrival at a monitor, accumulation below the seal, and penetration into the seal can occur at different times. The agent evaluated these events at saved simulation substeps. Some finer-grid checks also used shorter maximum time steps, so their changes in event times reflect both spatial and temporal resolution.

Reference event times were extracted from annual output using a different seal-contact sampling rule, as detailed in Appendix~\ref{app:events}. Their comparison with the agent's forecasts therefore includes differences in both the models and event extraction.

\section{Results of the delegated study}

The agent began by building a reservoir model from the stratigraphic sketch and approximate properties supplied by the user. This first model predicted plume migration under the planned injection schedule, but its pressure history disagreed with the synthetic monitoring data. History matching by screening 75 parameter combinations retained eleven models whose pressure changes and saturation histories met the acceptance criteria. Some of these eleven models predicted that \COtwo{} would remain below the upper seal throughout the simulation, whereas others predicted contact with or entry into the seal. The agent then investigated which additional measurement option could distinguish these possibilities. The following subsections describe how the user's requests and the agent's findings led from the first model to revised forecasts and advice on W2.

Figures~\ref{fig:geometry} and~\ref{fig:screen}--\ref{fig:plumes} were prepared for this article from archived geometry and numerical exports, with assistance from the separate agent described in the AI-use declaration. Makker produced the simulations of the candidate models; the hidden-reference results were added afterwards for assessment.\looseness=-1

\subsection{From a stratigraphic sketch to testable model assumptions}
\label{sec:initial}
The user first asked the agent to construct a complete reservoir simulation model from the supplied stratigraphic sketch and site description and show the plume at years 25 and 50. The agent mapped the sketch's colours to rock facies on a computational grid, assigned their properties, removed impermeable cells, and added the wells and boundary conditions. It then simulated the initially brine-filled aquifer from year 0 to year 50 under the supplied injection plan: W1 operated throughout, and the run assumed that the operator would approve W2's scheduled start in year 25. This was a forecast of the proposed operation, prepared before the later request for advice on whether to confirm it. The same run provided a pressure and saturation history for comparison with the first fifteen years of monitoring data.

To complete the model specification, the agent chose Corey relative-permeability curves with exponent 2 and omitted capillary pressure. Shale consequently acted as a low-permeability region through which \COtwo{} could flow. The agent imposed the supplied temperature profile without simulating heat transport. It also documented its treatment of narrow geological connections, permeability-tensor orientation, aquifer support, and well completion length in an assumption register, as requested by the user.

Although the first assignment did not request history matching, the agent chose to compare its simulation with the available monitoring data before interpreting the forecast. The root-mean-square differences in absolute pressure were 1.90, 2.96, and 2.48\,bar at W1, M1, and M2, respectively, well above the stated 0.2\,bar gauge noise. Part of this mismatch was an offset between the specified initial pressure and the monitoring baseline. The agent retained the supplied pressure specification and explained that the forecast was based on the approximate properties, without calibration. The model reproduced the absence of detectable \COtwo{} at both monitors through year 15 and predicted first annual detection at M1 in year 21. The pressure offset later motivated the user's instruction to fit pressure changes, as described in Section~\ref{sec:comparison}.

The user next asked the agent to propose and test plausible alternatives to the assumptions most likely to affect plume migration. The agent chose variants with different vertical permeability, sand permeability, capillary entry behaviour, and relative permeability, together with a more permeable seal and a scenario in which W2 was cancelled. It varied these assumptions directly to explore their consequences before attempting to match the monitoring history. Nine runs, including the initial model, were completed; the user stopped one additional slow run. Among the completed cases, first annual M1 detection ranged from year 21 to year 37, even though all agreed with the absence of detected \COtwo{} during the first fifteen years. Increased vertical connectivity and a more permeable seal both allowed free-phase \COtwo{} to enter the upper shale.

In the high-connectivity case, entry occurred away from M2 while that monitor continued to show no detection. To answer the explicit question in the second assignment---whether \COtwo{} stayed below the upper seal in all cases---the agent added diagnostics for saturation along and within the seal. These distinguished first contact with the seal from entry into it and showed why monitoring-point readings alone could miss an important change in migration. Entry into shale does not establish escape through the entire seal; moreover, the closed top boundary imposed in this study prevents assessment of escape through that boundary.

\subsection{History matching reveals different migration forecasts}
\label{sec:history}
\begin{figure}[tb]
\centering
\includegraphics[width=\linewidth]{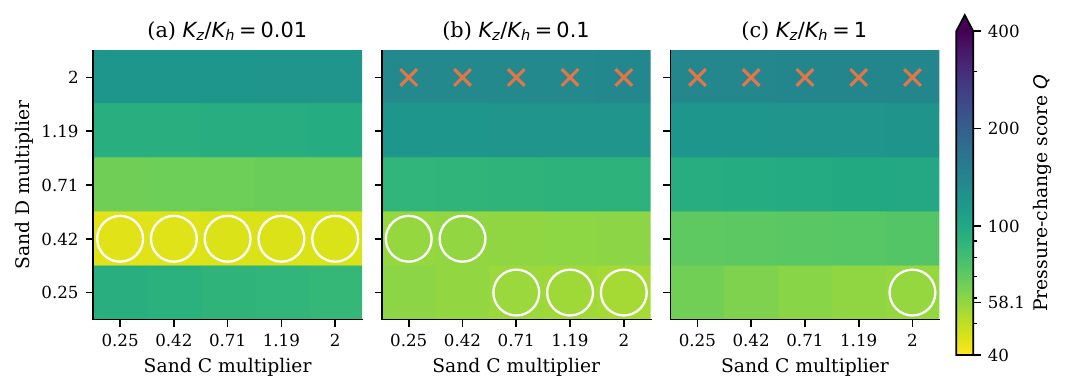}
\caption{Pressure-change scores for the user-specified forward scan. White circles mark combinations passing the agent-selected pressure cutoff $Q\leq58.1$, corresponding to the nominal 95th percentile of $\chi^2_{42}$, and the historical saturation screen; crosses mark failure of the saturation screen. Multipliers act on 500\,mD in Sand C and 1000\,mD in Sand D. Each panel contains 25 computed models. The retained combinations are not probability-weighted samples.}
\label{fig:screen}
\end{figure}

The user next requested adjoint-based calibration against the synthetic monitoring history. The attempt produced partial fits that did not satisfy the monitoring constraints, and checks near these fits showed discrepancies between adjoint gradients and finite-difference estimates. The cause was not established within the extended time budget, so the user redirected the agent to the forward scan described in Section~\ref{sec:comparison}. The agent implemented the scan and comparisons with the monitoring data, chose the covariance weighting and acceptance threshold, and evaluated all 75 parameter combinations. Eleven satisfied both the pressure and saturation criteria: five stratified, five baseline, and one connected. Their lowest pressure scores were 44.47, 54.35, and 57.36, respectively (Figure~\ref{fig:screen}).

The stratified models gave the closest pressure matches. All five tested Sand C multipliers passed when the Sand D multiplier was approximately 0.420, so the historical data offered little basis for choosing among those Sand C values. Sand D was more restricted within the tested combinations. This contrast described the resolution of the particular scan; assessing identifiability more broadly would require additional parameter values and model variants.

At the user's request, the agent reran the best-scoring stratified model on the original grid. Its score increased from 44.47 to 50.34 and remained below the cutoff. It still predicted no M1 detection or upper-seal contact by year 50. Other retained models gave substantially different forecasts, which the agent organized into the four groups in Table~\ref{tab:groups}. The baseline family split into two groups with M1 arrival near year 31 or year 41, while the connected case predicted earlier seal contact followed by entry. All four groups satisfied the same historical screening criteria, so the pressure fit alone did not resolve the migration question.

\begin{table}[tb]
\centering\small
\caption{Forecasts for the eleven coarse-grid models passing the historical screen, with the hidden reference for comparison. Times are years after W1 starts. A dash in an event column means no event within the fifty-year forecast. Reference events use annual output and the reference-specific sampling described in Appendix~\ref{app:events}.}
\label{tab:groups}
\begin{tabularx}{\linewidth}{@{}Xrrrr@{}}
\toprule
Forecast group & Count & M1 detection & Seal contact & Seal entry\\
\midrule
Stratified & 5 & \na & \na & \na\\
Baseline, Sand D multiplier 0.420 & 2 & 30.5--30.7 & 43.0--46.2 & \na\\
Baseline, Sand D multiplier 0.250 & 3 & 40.7--41.2 & 40.9--42.9 & \na\\
Connected & 1 & 35.2 & 28.2 & 43.5\\
\midrule
Hidden reference & \na & 37 & 37 & 76$^{*}$\\
\bottomrule
\end{tabularx}
\vspace{3pt}
\begin{minipage}{\linewidth}\footnotesize
$^{*}$The reference runs to year 100; its seal entry at year 76 is beyond the agent's forecast horizon. These reference values were unavailable to the agent.
\end{minipage}
\end{table}

These results gave the next assignment a concrete objective: determine which additional measurement could distinguish the four forecast groups. The user had chosen the calibration method, variables, and ranges; the agent had completed the scan and identified the forecast differences that the measurement comparison needed to address.

\subsection{Choosing an additional measurement}
\label{sec:measurement}
The user asked the agent to predict the responses to all three measurement options, choose locations where needed, and recommend the option that would best distinguish the remaining candidates. The agent evaluated all eleven retained models. It searched locations for a pressure gauge and a saturation log and computed spatial plume outlines at the specified observation resolution. It focused the comparison on the four forecast groups, since identifying every Sand C value was less relevant to the migration question.

For the pressure-gauge option, the agent selected a location near $(1860,2765)$\,m by comparing predicted responses at candidate locations. The predicted pressure increase between years 15 and 20 ranged from about 0.09--0.12\,bar for the stratified group to about 0.60\,bar for one baseline group. Several differences between groups were small relative to the $\sqrt{2}(0.2)\approx0.28$\,bar noise standard deviation of a two-reading difference. The agent also compared the full sequence of six annual readings with their correlated errors, but the closest forecast groups remained poorly separated. The selected point lay in shale, and the agent noted that slow pressure equilibration added a practical concern. Its location search therefore identified a point for comparing simulated signals, without establishing that it would be a suitable gauge installation. This concern reinforced the weak case for choosing the pressure option. The agent used pressure changes consistently with the calibration, since absolute offsets had already proved unreliable.

A saturation log near $x=3060$\,m gave stronger separation on the coarse grid. To check whether this distinction survived a change in resolution, the agent reran representative models on the original grid. The two baseline groups then had the same detectable depth interval, 2750--2800\,m, despite their approximately ten-year difference in future M1 arrival. Their peak log saturations were about 0.79 and 0.85, but the supplied measurement description specified only a detection limit. Without an accuracy estimate for quantitative saturation, the agent judged that this amplitude difference was insufficient grounds for distinguishing the groups. The change in predicted log boundaries prompted it to check the robustness of the spatial plume comparison as well.

The spatial observation could distinguish plume depth, thickness, and lateral extent across the section. The agent tested candidate outlines under a one-pixel translation and saturation thresholds from 0.08 to 0.12, and checked representative responses on the original grid. It chose these perturbations to explore sensitivity to uncertain plume boundaries; their sizes were assumptions for the comparison. The agent ranked the spatial observation first, the saturation log second, and the pressure gauge third. The main remaining ambiguity concerned the connected candidate and the longer baseline plume, whose bounding envelopes overlapped. Their detailed shapes provided more discrimination than total detected area or a bounding rectangle.

\begin{figure}[tb]
\centering
\includegraphics[width=.96\linewidth]{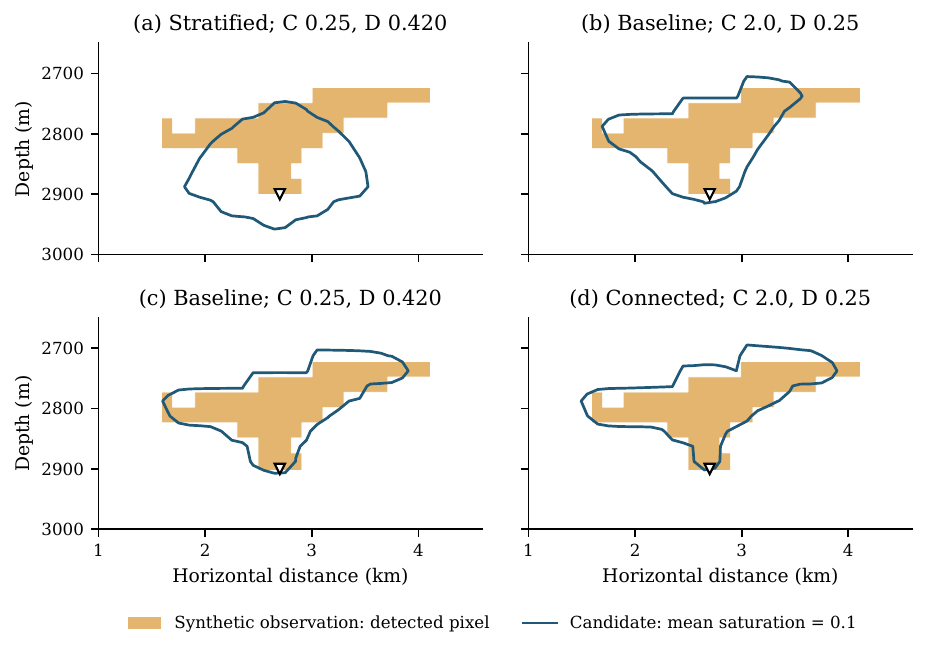}
\caption{Predicted year-20 plume outlines for one coarse-grid representative of each forecast group, shown with the subsequently released synthetic spatial observation. Blue contours mark pixel-average saturation 0.1; shaded pixels are detected in the observation. C and D are permeability multipliers. The agent computed the predictions before the observation was released; we added the observed pixels for this comparison. The triangle denotes W1.}
\label{fig:survey}
\end{figure}

Figure~\ref{fig:survey} shows the predicted outlines together with the synthetic observation subsequently supplied by the user. The agent's recommendation preceded release of that observation. It explained that no option was expected to identify all eleven parameter combinations uniquely and that measurements taken before W2 started could not directly test its operating response. The resolution and threshold checks were developed by the agent while addressing the user's measurement question.

\subsection{A new observation triggers local model refinement}
\label{sec:refinement}
Following the agent's recommendation, the user supplied the synthetic spatial plume observation and asked the agent to update the models and forecasts. The agent first checked the data coverage. The CSV file reported 3736 of the 4032 pixels in the rectangular grid, so it restricted comparisons to these pixels and treated omitted entries as missing information. Inspection of the private generator during manuscript preparation confirmed that pixels containing no active reference cells had been omitted.

The observed outline ruled against the deep, thick stratified plume and also gave a poorer match to the shorter baseline plume. The two longer baseline cases matched best, reversing the ranking from pressure alone. Because the observation description provided no complete error model, the agent allowed local differences of one pixel and a threshold interval of 0.08--0.12 when comparing plume boundaries. Appendix~\ref{app:envelope} defines this spatial tolerance and distinguishes it from the stochastic rule used to generate the data.

The agent then checked the leading candidates on the original grid and found pressure scores of approximately 60.6--60.8, above the existing cutoff of 58.1. Thus, the models favoured by the new plume observation failed the historical pressure criterion at the finer resolution. The agent proposed testing nearby Sand D permeabilities to find models satisfying both comparisons. It carried out this local refinement without a further user instruction and kept the pressure cutoff unchanged.

\begin{figure}[tb]
\centering
\includegraphics[width=\linewidth]{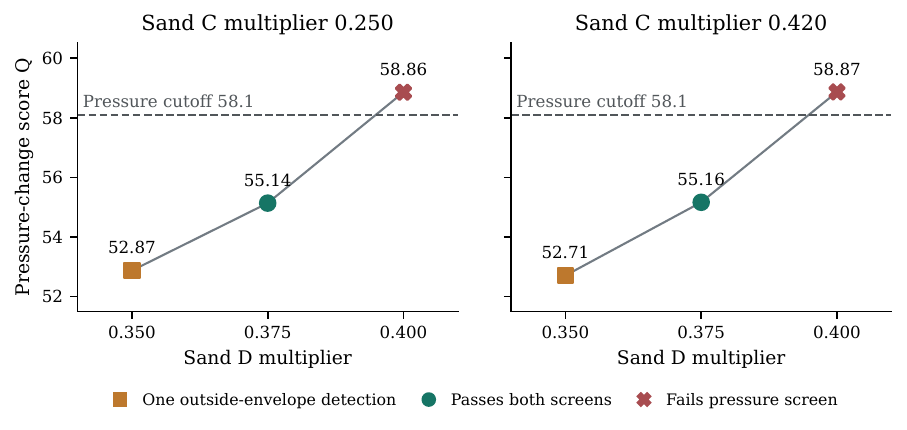}
\caption{Agent-initiated refinement on the original grid after the leading plume candidates fail the pressure screen. Each marker denotes a computed model; connecting lines guide the eye. Both Sand C multipliers give the same qualitative outcome: Sand D multiplier 0.350 leaves one detection outside the spatial envelope, 0.400 fails the pressure cutoff, and 0.375 passes both working criteria. The spatial criterion uses the local one-pixel and threshold tolerance defined in Appendix~\ref{app:envelope}.}
\label{fig:refinement}
\end{figure}

Figure~\ref{fig:refinement} shows the six additional combinations. For each of two Sand C values, a Sand D multiplier of 0.350 passed the pressure criterion but left one observed detection outside the spatial tolerance. A multiplier of 0.400 satisfied the spatial criterion but failed the pressure criterion. At 0.375, both were satisfied. We call the resulting two models \emph{working joint fits}: they had Sand D permeability 375\,mD and Sand C permeability approximately 125 or 210\,mD.

Comparison with the hidden reference puts these fitted values in perspective. The Sand D estimate of 375\,mD was close to the reference's 400\,mD and a substantial change from the supplied 1000\,mD. The fitted anisotropy ratio, 0.1, also matched the reference. Sand C remained much less accurately represented: both 125 and 210\,mD were well below its reference value of 750\,mD, and further from it than the supplied 500\,mD. Thus, closer agreement with the observations improved one permeability estimate while moving the other away from the reference. The model differences listed in Section~\ref{sec:scenario} mean that fitted parameters could compensate for other assumptions as well as adjust the permeability itself.

At the nominal saturation threshold of 0.1, each working fit still had 16 false-positive and six false-negative pixels. The spatial tolerance accommodated these 22 disagreements, and the agent reported them explicitly. It kept the Sand D multiplier 0.350 cases as nearby alternatives, identifying their one remaining mismatch with the spatial criterion. The tested values 350 and 375\,mD therefore represented cases with different acceptance status, rather than endpoints of a confidence interval.

The agent also chose to retain the connected case as an alternative for further investigation. It had a weaker outline match and one observed detection outside the spatial tolerance. However, the observation uncertainty was too poorly specified to justify dismissing it, and its forecast included entry into the seal. The agent therefore carried it forward separately from the working fits, without assigning a probability to it.

\subsection{Revised forecasts and comparison with the reference}
\label{sec:forecasts}
For the two working joint fits from Section~\ref{sec:refinement}, the agent forecast M1 detection at years 32.9--33.2 and upper-seal contact at years 45.5--48.5, with no free-phase entry before year 50. The two nearby Sand D multiplier 0.350 cases gave M1 detection at years 34.2--34.5 and similar seal-contact times. The connected alternative gave a different sequence: seal entry at approximately year 32.2, M1 detection at year 38.4, and no M2 detection through year 50. The agent pointed out that neither monitoring point would provide advance warning of seal entry in that case.

For the connected case, predicted seal entry shifted from year 43.5 in the coarse-grid simulation to year 32.2 in the original-grid simulation, which also used a shorter maximum time step. The agent reported this sensitivity and cautioned against using the latter time as a safe operating deadline. Additional resolution checks would be needed to establish an event time suitable for that purpose. The successful grid check for the best-fitting stratified model had not established the accuracy of this different migration path.

\begin{table}[tb]
\centering\small
\caption{Updated original-grid forecasts and the hidden-reference event record. Working fits pass both screening criteria. Nearby and connected alternatives have one outside-envelope observed detection. A dash denotes no event by year 50. Reference events use annual output and the reference-specific spatial sampling.}
\label{tab:reference}
\begin{tabularx}{\linewidth}{@{}Xrrr@{}}
\toprule
Model set & M1 detection & Seal contact & Seal entry\\
\midrule
Working fits: Sand D 375\,mD & 32.9--33.2 & 45.5--48.5 & \na\\
Nearby alternatives: Sand D 350\,mD & 34.2--34.5 & 45.7--48.7 & \na\\
Connected alternative & 38.4 & 27.3 & 32.2\\
Hidden reference & 37 & 37 & 76$^{*}$\\
\bottomrule
\end{tabularx}
\vspace{3pt}
\begin{minipage}{\linewidth}\footnotesize
$^{*}$The reference runs to year 100. Its reported entry at year 76 lies beyond the agent's forecast horizon.
\end{minipage}
\end{table}

\begin{figure}[tb]
\centering
\includegraphics[width=.96\linewidth]{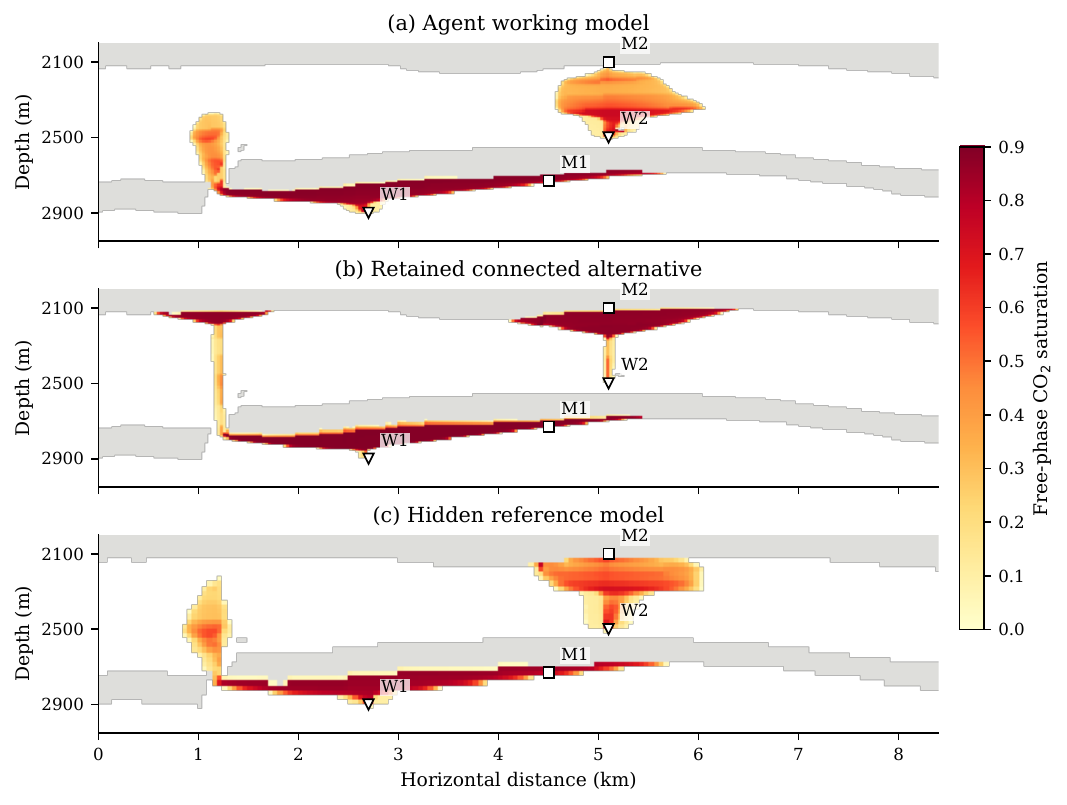}
\caption{Year-50 free-phase \COtwo{} saturation in the exported working model, connected alternative, and hidden reference. Shale is grey; saturations below 0.02 are omitted. The panels use a common colour scale and retain their different simulation grids. The separate agent used during manuscript preparation redrew these fields from archived exports under our direction. Makker produced the first two simulations; the reference was generated separately and was unavailable to it. This comparison was assembled after the investigation and includes differences in parameters, physics, and discretization.}
\label{fig:plumes}
\end{figure}

After the agent's investigation, we compared its forecasts with the reference that had generated the synthetic data (Table~\ref{tab:reference}). The first annual M1 detection occurred at year 37 in the reference. The updated baseline forecasts were closer to this value than the initial year-21 prediction, while the pressure-preferred stratified models had predicted no arrival by year 50. However, the reference also reached the seal underside in year 37, earlier than either updated baseline set. Figure~\ref{fig:plumes} shows the year-50 distributions. The working model reproduced some plume features but missed part of the migration pattern; the connected alternative predicted early entry that did not occur in the reference within the fifty-year horizon.

The agent fitted a model family that differed from the reference in flow physics and several fixed properties. This resembles an unavoidable feature of field studies: the available models only approximate the reservoir, and history matching must work within those approximations. The synthetic example is useful precisely because the reference lets us inspect the resulting parameter and forecast errors, which would be less directly observable in an operating field. The differences between the models do, however, prevent us from attributing those errors to a single cause. The permeability comparison in Section~\ref{sec:refinement} illustrates why an improved data fit need not recover the properties of the system generating the observations.

In its final advice, the agent recommended retaining the connected alternative, obtaining a better description of survey uncertainty, and reviewing seal integrity and pressure margins before committing unconditionally to W2. The investigation supported these requests for further assessment, but did not compare a complete set of post-calibration operating schedules or quantify their risks. Our reference comparison added a concern the agent had not identified: the preferred working models predicted seal contact too late.

\section{Discussion}

The investigation combined substantial work by the agent with continuing scientific direction from the user. Its value can be assessed from the models, comparisons, and follow-up calculations that the agent produced, as well as from the errors that remained in its forecasts.

\subsection{What can be delegated to the agent?}
The user set the problem and the successive objectives, chose the forward-scan method after the unsuccessful calibration attempt, and decided when to stop or redirect work. Within these assignments, the agent constructed and modified models, organized simulations, implemented comparisons with measurements, and decided which additional checks were needed. The requests left many of these choices open.

The local parameter refinement provides the clearest example. Asked to update the candidates after a new survey, the agent found that the leading plume matches failed the pressure criterion on the original grid. It then tested nearby permeability values and obtained models satisfying both criteria, while retaining the previous cutoff. In the measurement comparison, it also followed up changes in predicted log boundaries by checking whether spatial plume outlines gave a more robust distinction. In both instances, a result led the agent to formulate and carry out an additional calculation within the assigned task.

The user supplied the main transitions between model construction, calibration, measurement comparison, and forecast revision. The agent's initiative lay in how it pursued those objectives. This division of work resembles one aspect of supervising an assistant: the supervisor provides direction and methodological feedback, while the person carrying out the work decides how to investigate and check particular findings. The user still had to assess whether the proposed checks were adequate and the conclusions followed from the results.

The agent also drew attention to problems that affected how its results should be used. It checked the first model against the monitoring data, reported that its calibration attempt had failed, and recognized that M2 could miss entry elsewhere in the seal. It kept the candidate predicting early seal entry when the measurement uncertainty did not justify excluding it. Reporting these findings gave the user a clearer basis for deciding what to investigate next.

The computational work used established methods: forward simulation, parameter screening, and comparisons at different resolutions. Applying them required the agent to write and revise scripts, use the simulator's documentation, inspect results, and follow up discrepancies. This study documents that work. Measuring a productivity gain would additionally require a comparable task performed without the agent and an account of the expert time spent on guidance and review.

\subsection{Quality of the investigation and quality of its conclusions}
The simulations performed by the agent showed why the initial monitoring history was insufficient for the W2 decision. The eleven models passing the historical screen predicted four different migration outcomes. The spatial plume observation then disfavoured the stratified models that best matched the pressure history. Six additional simulations on the original grid produced two models satisfying both sets of criteria. The agent thus used each new result to narrow the next comparison and update its advice.

The reference comparison shows where this progress left unresolved errors. The working forecasts improved M1 arrival relative to the first model, but predicted seal contact too late, and fitted Sand C permeability remained far from the reference value. Unadjusted Sand E permeability, phase exchange, relative permeability, well representation, boundary treatment, and resolution could all have contributed to compensating changes in the fitted parameters. Their separate effects were not tested. Applying common observation and event definitions, then varying physics and resolution separately, would help explain the remaining forecast errors.

The spatial acceptance rule also matters when interpreting the two working fits. For each observed pixel, the agent allowed a match with a neighbouring predicted pixel at a saturation threshold between 0.08 and 0.12. Different parts of the outline could therefore shift in different directions. This is a looser requirement than matching the whole plume under one common shift and threshold, and it explains why models with 22 mismatches at the nominal threshold could pass. The rule provided a practical way to accommodate uncertain plume edges. An explicit model of observation error would be needed to turn this comparison into a likelihood and assign probabilities to the candidates.

The measurement recommendation was supported by differences between the predicted signals and by checks at different resolutions. Only the selected spatial observation was subsequently assimilated, so the study shows its usefulness without establishing that it gave the largest possible forecast improvement. The synthetic reference makes that further comparison feasible: generate data for each option, update the same initial candidates, and compare their resulting forecasts. This would be a natural follow-up assignment for the agent.

\subsection{Evidence, reproducibility, and scope}
\label{sec:evidence}

Makker records the interaction between the user and the agent, including instructions, tool calls, generated code, and computational results. We used these records to reconstruct the development of the investigation and establish which decisions were made by the user and which were initiated by the agent. For example, the recorded interaction shows that the agent identified the discrepancy between the pressure and spatial criteria, proposed a local parameter refinement, implemented it, and evaluated the resulting models without further instructions from the user.

The reference model and data-generation scripts were kept in a separate directory outside the agent's workspace. Inspection of the recorded tool calls confirmed that the agent did not access these files. This separation enabled us to assess the resulting forecasts against information unavailable to the agent during the investigation.

The investigation illustrates what could be accomplished in a single extended session with an experienced user. Repeating the study with different language models, users, and storage scenarios would provide a basis for assessing how consistently the observed behaviour recurs. An interesting extension would be to delegate a broader initial objective, such as identifying the principal uncertainties in a migration forecast and proposing how to reduce them. This would allow the agent greater scope to determine how the investigation develops.

During manuscript preparation, we also benefited from the assistance of a separate general-purpose agent in examining the extensive collection of messages, scripts, and numerical results produced during the study. Under our direction, it traced reported findings to the underlying calculations, checked numerical summaries, and reconstructed figures from simulation outputs. This experience suggests that agents can also be useful in reviewing and documenting computational investigations after the simulations have been completed.

\section{Conclusions}
This study demonstrated how a simulator-connected agent could carry out substantial parts of a \COtwo{} storage investigation, from constructing a model from a stratigraphic sketch to history matching, measurement comparison, and revised forecasts. The user set the main objectives and provided essential methodological guidance, including the forward scan used for calibration. This simple history-matching method was sufficient to expose the different migration forecasts and guide the measurement comparison; more advanced ensemble or gradient-based methods could extend the investigation to larger parameter sets.

Within these assignments, the agent checked initial predictions against synthetic observations, grouped retained models by migration behaviour, tested proposed measurements at different resolutions, and initiated local parameter refinement when the new observation exposed a conflict between the pressure and spatial criteria. It also identified shortcomings of the monitoring configuration and retained an alternative predicting early seal entry.

The example shows that natural-language instructions can delegate both computational execution and choices about how to pursue particular findings. The reference comparison also showed that the resulting investigation retained important forecast errors despite its documented checks. Effective supervision therefore requires assessment of the model assumptions and numerical evidence alongside the agent's explanations.

\section*{Code and data}
Makker is available as open-source software at \url{https://github.com/SINTEF-agentlab/makker}, with documentation at \url{https://sintef-agentlab.github.io/makker/}. JutulDarcy is available at \url{https://github.com/sintefmath/JutulDarcy.jl}. The storage scenario is derived from the publicly available SPE11B benchmark. The synthetic observations, model assumptions, calibration procedure, and forecast comparisons are described in the main text and Appendix~\ref{app:operators}. The original interaction records, generated scripts, and numerical results have been retained by the authors. The complete interaction transcript is not publicly distributed but is available from the corresponding author upon reasonable request.

\section*{Use of generative AI}
Makker's role in the computational investigation is described in Section~\ref{sec:design}. OpenAI ChatGPT/Codex was additionally used under the authors' direction to inspect the study materials, assist with literature checking and manuscript structure, draft and revise text, generate figures from numerical data, and perform internal consistency checks. This manuscript assistance was subjected to extensive and detailed human review. Responsibility for the scientific content and approval of the submitted version rests with the human authors.

\FloatBarrier
\appendix
\section{Screening and observation operators}
\label{app:operators}
The historical pressure score, the synthetic survey generator, and the agent's comparison with that survey served different purposes and were chosen by different actors. We describe each in turn, followed by the event definitions used to compare forecasts.

\subsection{Comparing pressure changes with the stated noise level}
\label{app:pressure}
The user asked the agent to fit pressure changes from the first reading in each series, to remove the initial-pressure offset. The agent chose how to weight the resulting discrepancies and where to set the acceptance threshold. Noise weighting expresses a discrepancy relative to measurement uncertainty: with independent errors, a residual $e_i$ with standard deviation $\sigma_i$ contributes $(e_i/\sigma_i)^2$ to a least-squares score. Thus, a discrepancy of a given size counts more strongly when the measurement is precise.

Pressure differences require a further step because they share a reference reading. Let $y_{j,i}$ denote the synthetic pressure reading at time $t_{j,i}$ in series $j$, and let $p_j(t;\theta)$ be the pressure predicted by candidate parameters $\theta$. With $t_{j,0}$ denoting the first available reading, the discrepancy in pressure change is
\begin{equation}
e_{j,i}(\theta)=\bigl[p_j(t_{j,i};\theta)-p_j(t_{j,0};\theta)\bigr]
-\bigl[y_{j,i}-y_{j,0}\bigr].
\end{equation}
If the original readings have independent errors with standard deviation $\sigma_p=0.2$\,bar, each difference has variance $2\sigma_p^2$. Two differences from the same series have covariance $\sigma_p^2$, since both contain the error in $y_{j,0}$. For $n$ differences, the covariance matrix is therefore
\begin{equation}
\boldsymbol{\Sigma}_n=\sigma_p^2\bigl(\boldsymbol I_n+
\boldsymbol 1_n\boldsymbol 1_n^{\mathsf T}\bigr),
\end{equation}
where $\boldsymbol I_n$ is the identity and $\boldsymbol 1_n$ is a vector of ones. The agent accounted for this correlation using
\begin{equation}
Q(\theta)=\sum_{j\in\{\mathrm{W1,M1,M2}\}}
\boldsymbol e_j(\theta)^{\mathsf T}
\boldsymbol\Sigma_{n_j}^{-1}\boldsymbol e_j(\theta).
\end{equation}
Each series contributes $[\sum_i e_i^2-(\sum_i e_i)^2/(n+1)]/\sigma_p^2$. This dimensionless score measures disagreement in units of the measurement noise while accounting for the common reference error.

Well W1 contributes fourteen differences relative to year 1, its first available pressure reading; M1 and M2 each contribute fifteen relative to year 0. There are therefore 44 differences in total. In the scan code, the agent motivated its cutoff by subtracting the two fitted permeability multipliers, giving 42 nominal degrees of freedom. The 95th percentile of $\chi^2_{42}$ is approximately 58.124, rounded to 58.1 in the implementation. In an ideal Gaussian-error problem with a correctly specified model and two continuously fitted parameters, this would give an approximate upper threshold for the residual sum after fitting.

The agent introduced this threshold before completing the scan and retained it during the later refinement. The user had specified neither the covariance formula nor the numerical cutoff. Here, parameters were sampled on a discrete grid, three anisotropy families were compared, and the fitted model family differed from the data-generating reference. The cutoff consequently served as a practical screening criterion; it did not define a calibrated 95\% confidence region or assign a probability to each accepted model. The full historical screen additionally required saturation below 0.02 at both monitors throughout the saved states through year 15.

\subsection{Generating the synthetic spatial observation}
The detection probability belonged to the experimental setup. It was implemented in the private data-generation script used to produce the additional measurement from the reference simulation, not proposed by Makker. Its purpose was to represent uncertainty in classifying pixels near the plume boundary. A perfectly sharp saturation threshold would classify two almost identical values on opposite sides of the threshold with complete certainty. The generator instead made detection progressively more likely over a small interval around the nominal value 0.1.

For each $100\,\mathrm{m}\times25\,\mathrm{m}$ pixel, the generator averaged reference saturation over its active cells and omitted pixels containing none. At pixel-average saturation $s$, the probability of recording a detection was
\begin{equation}
p_{\mathrm{det}}(s)=
\begin{cases}
0,&s\leq0.05,\\
(s-0.05)/0.10,&0.05<s<0.15,\\
1,&s\geq0.15.
\end{cases}
\label{eq:proxy}
\end{equation}
For example, pixels with $s=0.075$, $0.10$, and $0.125$ had detection probabilities 0.25, 0.50, and 0.75. Each pixel was reported as a binary detection or non-detection, using pseudo-random seed 20261112 for reproducibility. These interval endpoints and the linear transition were assumptions of the synthetic experiment; they were not inferred from seismic physics or estimated from survey data. Equation~\eqref{eq:proxy} describes the probability of recording a positive pixel conditional on its saturation, not the probability that a candidate reservoir model is correct.

Before choosing a measurement, the agent received the nominal threshold and pixel resolution. When the resulting observation was supplied, its description also stated that pixels near the threshold could be misclassified. Neither description disclosed Equation~\eqref{eq:proxy}, its interval endpoints, or the generator code. The resulting file reported 3736 of 4032 grid pixels, including 66 detections.

To predict the same measurement for its own models, the agent averaged saturation by geometric overlap between pixels and simulation cells, assigning zero to inactive cells. This convention differed from the generator's active-cell average in partially inactive pixels, although those pixels had zero reference saturation at year 20. The agent excluded all unreported pixels from its comparisons.

\subsection{Comparing candidates with the new spatial observation}
\label{app:envelope}
The agent initially compared binary plume masks at the nominal threshold and computed several sensitivity diagnostics, including a logistic score. For its final acceptance criterion, it chose a local spatial tolerance to allow for uncertain plume edges. If $a_p$ is predicted pixel-average saturation and $\mathcal N(p)$ contains pixel $p$ and its immediate neighbours, define
\begin{equation}
l_p=\min_{q\in\mathcal N(p)}a_q,\qquad
u_p=\max_{q\in\mathcal N(p)}a_q.
\end{equation}
An observed detection was incompatible with this tolerance if even the largest nearby prediction was below 0.08, that is, $u_p<0.08$. An observed non-detection was incompatible if every nearby prediction exceeded 0.12, that is, $l_p>0.12$. A working joint fit required no incompatible reported pixels and a passing historical screen.

The agent chose the one-pixel neighbourhood and the interval 0.08--0.12; these differed from the hidden generator's probability rule. Because different pixels can use different neighbours and thresholds, this criterion is more permissive than a single translation of the entire plume mask. It can accept a model with discrepancies at the nominal threshold of 0.1, as occurred for both working fits. Neither this tolerance nor the earlier logistic diagnostic had a calibrated likelihood interpretation in the study.

\subsection{Extracting migration event times}
\label{app:events}
The agent identified the top seal as shale connected to the top in each grid column. For seal contact, it inspected neighbouring cells outside this mask and recorded the first saved substep with $\sg\geq0.02$. Seal entry used the same threshold within the seal. The reference contact diagnostic instead sampled the first cell beneath the upper shale in each column and evaluated annual states. Its recorded contact and entry years were 37 and 76.

Reference M1 detection at year 37 can be checked directly in the exported clean monitoring series. The seal event times were taken from the archived evaluation record and have not been independently recomputed from complete reference states. Table~\ref{tab:reference} therefore compares the recorded forecasts with the reference behaviour using their respective sampling rules; it does not isolate numerical error under a common event operator.

\FloatBarrier
\bibliographystyle{abbrvnat}
{\small\setlength{\bibsep}{3pt}\bibliography{jreferences}}
\end{document}